\documentclass{egpubl}
\usepackage{eurovis2027}

\SpecialIssueSubmission    

\CGFccby

\usepackage[T1]{fontenc}
\usepackage{dfadobe}  

\usepackage{cite}  
\BibtexOrBiblatex
\electronicVersion
\PrintedOrElectronic
\ifpdf \usepackage[pdftex]{graphicx} \pdfcompresslevel=9
\else \usepackage[dvips]{graphicx} \fi

\usepackage{egweblnk}

\makeatletter
\copyrightTextTitPag{}%
\copyrightTextRunPag{}%
\def\ps@titlepage{\let\@mkboth\@gobbletwo
  \def\@oddhead{}\def\@evenhead{}%
  \def\@oddfoot{}\def\@evenfoot{}%
  \let\sectionmark=\EmptySectionmark
  \let\subsectionmark=\EmptySubsectionmark}
\pdfSubject{}
\AtBeginDocument{\hypersetup{pdfsubject={},pdfkeywords={}}}
\makeatother

\usepackage{xcolor}
\definecolor{DiverseMagenta}{rgb}{0.75, 0.0, 0.75}
\definecolor{AccentBlue}{rgb}{0.0, 0.5, 1.0}

\usepackage{lipsum}
\usepackage{afterpage}
\usepackage{float}
\usepackage{amssymb}  %
\usepackage{tabularx}     %
\usepackage{wrapfig}
\usepackage{tabu}                      %
\usepackage{booktabs}                  %
\usepackage{mwe}                       %

\usepackage[most]{tcolorbox}
\definecolor{ColorOC}{HTML}{705F93}
\definecolor{ColorHC}{HTML}{6A86AF}
\definecolor{ColorC}{HTML}{B1313E}
\definecolor{ColorG}{HTML}{5872DD}

\usepackage{customlabels}
\usepackage{mathptmx}
\usepackage{enumitem}
\usepackage{cleveref}
\newcommand{\iviaparagraph}[1]{\refstepcounter{paragraph}\noindent\textbf{#1\ ---}\label{par:\theparagraph}}

\usepackage{tikz}
\usepackage{tcolorbox}
\usepackage{graphicx} 
\usepackage{subcaption}

\definecolor{Challenge_color}{HTML}{D96D77}
\definecolor{myGlobal}{HTML}{1b9e77}
\definecolor{myAxis}{HTML}{7570b3}

\newcommand{\DrawLine}{%
    \begin{tikzpicture}
    \path[use as bounding box] (0,0) -- (\linewidth,0);
    \draw[color=red!75!black,dashed,dash phase=2pt]
    (0-\kvtcb@leftlower-\kvtcb@boxsep,0)--
    (\linewidth+\kvtcb@rightlower+\kvtcb@boxsep,0);
    \end{tikzpicture}%
}

\newcommand{\dimension}[5]{
    \begin{tcolorbox}[
        fonttitle=\bfseries,
        coltitle=black,
        colbacktitle=#2!50,
        colback=#2!15, 
        colframe=#2,
        title={#1 \hfill #4}, %
        after skip=0.35em,
        left=3pt, right=3pt, top=3pt, bottom=3pt,
        boxsep=0pt,
        middle=0.4em,
        toptitle=2pt, bottomtitle=2pt,
        sharp corners=all,
        boxrule=0mm, leftrule=1mm
    ]

    #3

    \end{tcolorbox}%
    \noindent#5
}

\usepackage{tcolorbox}
\usepackage{tikz}

\usepackage{colortbl}
\usepackage{makecell}

\makeatletter
\newtcbox{\kwColorBox}[1][]{on line,fontupper=\footnotesize\sffamily\bfseries\small,boxrule=0.5pt,arc=2pt,coltext=#1,colback=#1!10!white,colframe=#1,boxsep=0pt,left=1.5pt,right=1.5pt,top=1.5pt,bottom=1.5pt}

\newtcbox{\kwColorBoxSpecial}[1][]{on line,fontupper=\footnotesize\sffamily\bfseries\small,boxrule=0.5pt,arc=2pt,coltext=white,colback=#1,colframe=#1,boxsep=0pt,left=1.5pt,right=1.5pt,top=1.5pt,bottom=1.5pt}

\newtcbox{\kwColorBoxSpecialContext}[1][]{on line,fontupper=\footnotesize\sffamily\bfseries\small,boxrule=0.5pt,arc=2pt,coltext=white,colback=#1,colframe=#1,boxsep=0pt,left=1.5pt,right=1.5pt,top=1.5pt,bottom=1.5pt}
\makeatother

\newcommand{\kwSpecialContext}[2]{%
    \begin{kwColorBoxSpecialContext}[#2]%
    {#1}%
    \end{kwColorBoxSpecialContext}%
}

\definecolor{ColorPrinciple}{HTML}{99BDB2}

\newcommand{\rawcontextdonotuse}[1]{\kwSpecialContext{#1}{ColorPrinciple}}
\newcommand{\refcontext}[1]{\hyperref[lmprinciple:#1]{\rawcontextdonotuse{#1}}}

\usepackage{tikz}

\newcommand{\blackcircle}[1]{%
  \tikz[baseline=(char.base)]{
    \node[shape=circle, fill=black, text=white, inner sep=0.5pt, font=\small\bfseries] (char) {#1};
  }%
}

\title[Intelligent Dialogue Augmentation Framework]%
      {\textbf{A Conceptual Framework for Intelligent Dialogue Augmentation with Interactive Visual Scaffolds} }

\author[M. Jansen op de Haar \& T. Stähle \& R. S. M. Chan \& K. Batziakoudi \& M. El-Assady]
{\parbox{\textwidth}{\centering M. Jansen op de Haar\thanks{authors contributed equally}$^{1}$\orcid{0009-0001-5983-8807}
        \, T. Stähle\footnotemark[1]$^{1}$\orcid{0009-0005-1673-592X} 
        \, R. S. M. Chan$^{1}$\orcid{0000-0001-5923-423X} 
        \, K.  Batziakoudi$^{1}$\orcid{0009-0003-7069-9339} 
        \, and M. El-Assady$^{1}$\orcid{0000-0001-8526-2613} 
        }
        \\
{\parbox{\textwidth}{\centering $^1$ETH Zürich, Switzerland}
}
}

\begin{document}

\teaser{
 \vspace{-3em}
 \includegraphics[width=\linewidth, alt={Overview figure showing the steps of knowledge externalization.}]{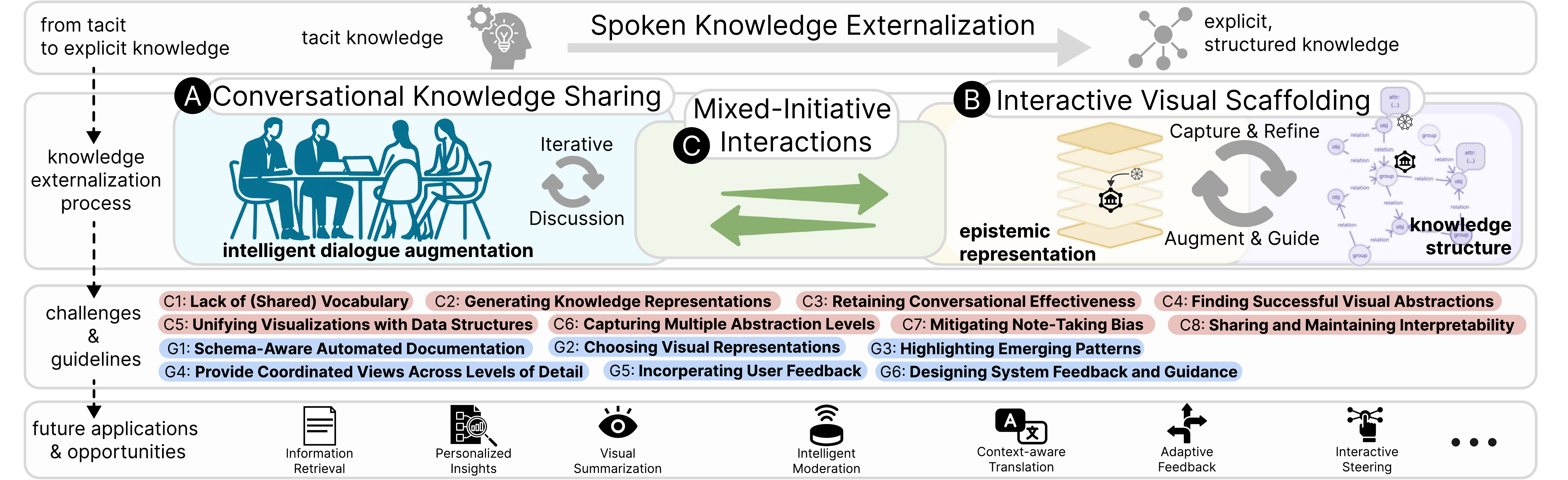}
 \centering
  \caption{%
  In our framework we illustrate the transition of tacit to explicit knowledge through three interconnected stages:  \protect\blackcircle{A} \textit{Conversational Knowledge Sharing}, where dialogue participants collaboratively surface insights; \protect\blackcircle{B} \textit{Interactive Visual Scaffolding}, where epistemic representations are refined, structured, and aligned with an underlying knowledge structure and \protect\blackcircle{C} \textit{Mixed-Initiative Interactions}, where systems and users co-construct meaning via visual scaffolds and intelligent interventions. Key challenges \forwardrefclb{C1}{ColorC}\,--\, \forwardrefclb{C8}{ColorC} and corresponding guidelines \forwardrefclb{G1}{ColorG}\,--\, \forwardrefclb{G6}{ColorG} are mapped across the framework, with several future applications.} %
\label{fig:teaser}
}

\maketitle
\begin{abstract}
    We introduce a conceptual framework for intelligent dialogue augmentation using interactive visual scaffolds. Spoken dialogue helps people make tacit knowledge explicit, yet the subjective, experience-based nature of this knowledge makes it difficult to elicit and represent in a shared form. Visual scaffolds can support this process by helping participants surface and contextualize ideas and build mutual understanding. Our framework examines how dialogue informs these visual representations, how they support further elicitation, and how users and systems could share initiative in this process. To inform the framework, we conducted semi-structured interviews with nine practitioners in organizational consulting and healthcare about their dialogue practices, use of visual scaffolds, and the support they envisioned from mixed-initiative systems. Drawing on prior literature and the interviews, we characterize spoken knowledge externalization and the role of visual scaffolds. We identify eight challenges in surfacing, representing, and sharing knowledge through dialogue. Building on these challenges and practitioners’ perspectives, we propose six formative design guidelines for mixed-initiative systems that use interactive visual scaffolds to support spoken knowledge externalization. We discuss these guidelines and opportunities for future applications.
%


\end{abstract}  

\section{Introduction}

\emph{Tacit knowledge} refers to internal, subjective, and experience-based knowledge that is hard to express, i.e., \textit{``being able to know more than we can tell''} \cite{polanyi1966tacit}.
During knowledge sharing for informed collective decision-making, it is essential that all stakeholders are able to make their tacit knowledge \emph{explicit} and, thus, available to others \cite{pinhanez2019machine}.
This process of converting \emph{tacit} knowledge into codified, \emph{explicit} knowledge is commonly referred to as \emph{knowledge externalization} and is described as the crucial initial step in the broader process of knowledge creation \cite{nonaka1994knowledge}.
Although many methods have been developed for eliciting experts' knowledge, in practice, it most naturally occurs through rounds of spoken dialogue, such as moderated group discussions and interviews, which we refer to as \textit{spoken knowledge externalization} \cite{hogan2016elicitation, johnson2002elicitation}.
However, dialogue can be a messy process, and such goal-driven dialogue has been shown to suffer from a number of issues, such as a mismatch in background knowledge, procrastination, or uneven engagement \cite{piorkowski2021multidisciplinary,arakawa2021mindless,  chan2025design}.
More fundamentally, knowledge externalization is inherently difficult as both the elicitation and representation of knowledge are challenging; i.e.,  tacit knowledge is hard to express and represent in a unified way, as it may be highly subjective and difficult to articulate \cite{nonaka1994knowledge}.

The burdens of knowledge externalization may be partially alleviated through \emph{facilitators} that augment such interactions by guiding elicitation and creating informative knowledge representations.
Aside from mediators acting as active facilitators between interlocutors \cite{simon2015liaison}, \textit{visual scaffolds}---external visual structures that help surface and contextualize ideas---have been shown to aid expression and mutual understanding \cite{polanyi1966tacit, bolinska2013epistemic, bolinska2016successful}.
Whereas a plethora of visual interactive tools exist that aim to make tacit knowledge explicit through expert data annotations \cite{lin2023datahunches, mccurdy2019externalizing, franke2019confidence}, little focus has been put on systems based on \emph{mixed-initiative} principles \cite{Horvitz99} that process and augment knowledge externalization directly from spoken dialogue---arguably, a more natural and open medium for knowledge sharing \cite{nonaka1994knowledge}.
Recent advances in language models make such systems increasingly feasible, yet designing them requires understanding how dialogue informs visual representations, how these representations support further elicitation, and how users and systems could collaborate and share initiative.

In this paper, we propose a conceptual framework~\cite{conceptualFramework} for intelligent dialogue augmentation connecting conversational knowledge sharing, visual scaffolding, and mixed-initiative interaction. We ground the framework in prior literature and interviews with nine practitioners in healthcare and organizational consultation whose work involves capturing, structuring, and communicating tacit knowledge in spoken dialogue. 
From these, we characterize spoken knowledge externalization and the role of visual scaffolds, identifying eight challenges pertaining to unguided spoken knowledge externalization \forwardrefclb{C1}{ColorC}\,--\, \forwardrefclb{C3}{ColorC} and visual scaffold use \forwardrefclb{C4}{ColorC}\,--\, \forwardrefclb{C8}{ColorC}. This characterization, together with the opportunities envisioned by practitioners, informs six formative design guidelines \forwardrefclb{G1}{ColorG}\,--\, \forwardrefclb{G6}{ColorG} for \emph{intelligent dialogue augmentation systems}.
Finally, we highlight how such mixed-initiative systems offer opportunities for richer documentation, adaptive summarization, reflective moderation, and active co-construction of understanding.
Together, the conceptual framework, identified challenges, and proposed guidelines provide a foundation for designing intelligent dialogue augmentation systems with interactive visual scaffolds.

\section{Background and Related Work}

\noindent\textbf{Knowledge Externalization  |  }
Nonaka's \cite{nonaka1994knowledge} model of knowledge creation differentiates between two types of knowledge: \emph{tacit} and \emph{explicit} knowledge. \emph{Tacit} knowledge is defined as internal, experience-based knowledge. 
It refers to subjective, personal mental models and, therefore, may be difficult to articulate \cite{johnson-laird1983mental}.
On the other hand, \emph{explicit} knowledge is codified information that can be captured and stored in records such as libraries, archives, or databases \cite{nonaka1994knowledge}.
In their broader framework, \emph{knowledge externalization}---the process of converting \textit{tacit perspectives} into \textit{explicit knowledge}---is defined as an essential component for future knowledge creation. This enables the explicit representation of tacit knowledge, and sharing beyond the initial group of interlocutors. Such externalization is modeled as an iterative process of successive dialogue, where communication between individuals aims to share tacit knowledge and build mutual understanding. %
However, as tacit knowledge is inherently difficult to articulate, Nonaka further highlights the necessity of dialogue facilitation, i.e., mechanisms that make it easier for a speaker to externalize tacit knowledge in a comprehensible manner. Metaphors, for instance, are discussed as a common linguistic mitigation strategy where an experience can be externalized by relating it to the model of another, more comprehensible one \cite{nonaka1994knowledge, jentner2018minions}.
Similarly, previous qualitative interview studies of multidisciplinary communication in data science teams highlight the need for facilitation \cite{piorkowski2021multidisciplinary, hou2017hacking}. While these works diagnose the problems, they offer limited insight into design interventions to support real-time elicitation and representation of tacit knowledge.

As \emph{\textbf{Spoken Knowledge Externalization}} (SKE) is not a firmly established or commonly used term, we use the background to first provide a precise scope of the study.
Building on Nonaka's \cite{nonaka1994knowledge} account of knowledge externalization, we use \emph{knowledge externalization} to describe the elicitation and articulation of tacit knowledge through spoken dialogue, supported by representations that can be developed, refined, and retained for later reuse. Our study focuses on three aspects:
  (1)~\textbf{\textit{verbally articulated}}, i.e., the main medium of the interaction is through speech, such as a group discussion or an interview;
    (2)~\textbf{\textit{eliciting domain-specific tacit knowledge}} and developing common ground between interlocutors;  and (3)~\textbf{\textit{storing a complete structured representation}} which allows for later reuse and knowledge transfer.

\noindent\textbf{Epistemic Representations and Visual Scaffolds |  }
A growing body of literature has explored epistemic representations as tools for supporting knowledge externalization. In this work, we focus on their role as visual scaffolds that help participants articulate, structure, and discuss emerging knowledge. Epistemic representations are surrogate artifacts such as diagrams, models, or visualizations used to reason about a target system that may be abstract or otherwise inaccessible \cite{swoyer1991structural, contessa2007scientific, bolinska2013epistemic}. Bolinska \cite{bolinska2016successful} defines these representations functionally: They may be used as investigative tools for conveying or gaining information about a target system, especially when direct observation or comprehension is difficult. A key requirement of such representations is their \emph{informativeness}---they must support users in drawing meaningful inferences about a subject. Su\'arez \cite{suarez2004inferential} further argues that their utility lies in enabling \emph{surrogative reasoning}, where users infer properties of the target by manipulating or interpreting the representation.
In practice, interactive visual scaffolds such as diagrams, sketching canvases, and structured templates have been shown to support knowledge generation \cite{sacha2014knowledge} by supporting shared understanding in collaborative settings \cite{1508227, haber-etal-2019-photobook, liu2025tsconnect, sha2025shareflows} and eliciting information sharing.
For instance, DataHunches \cite{lin2023datahunches} and Elicitation by Critiquing \cite{micallef2017elicitation} enable users to contribute tacit insights to visualizations through annotations and structured input. However, these studies focus on asynchronous or written interaction and require users to directly manipulate visual interfaces. Our work aims to extend this literature to synchronous, spoken knowledge externalization by identifying challenges and opportunities for using visual scaffolds in the design of dialogue augmentation systems.

\noindent\textbf{Dialogue Augmentation Systems  |  }
\textit{Dialogue augmentation systems} are interactive text-processing systems that enhance ongoing written or spoken dialogue through documentation, analysis, or intervention.
While technical limitations had previously inhibited real-time augmentation of dialogue, recent developments in speech processing---such as zero shot speech processing \cite{zero_shot}---have enabled them to interactively augment dialogue as increasingly adaptive and proactive agents. 
As such, these systems have been used extensively to mitigate common issues arising in various conversational settings, such as supporting recollection through documentation \cite{Kalnikaitundefined2012markup, li2021digital}, creativity support \cite{wang2010idea, liu2023visual, molinaleon2025talk}, decision support \cite{reicherts2022extending, Kalnikaitundefined2012markup, chiang2024devils}, and mediation \cite{yen2023storychat, govers2024mediation, shin2022chatbots}.
Yet, the dynamic nature of dialogue makes their integration a challenging design process. Namely, it requires careful design of system interface and user interaction, depending on the intended task and dialogue context \cite{chan2025design}. More specifically, Chan et al. \cite{chan2025design} conceptualize this along five dimensions: dialogue context, augmentation context, task, interaction, and model, highlighting how these dimensions jointly shape the system's role, behavior, and integration into ongoing dialogue.      
Our work focuses on dialogue augmentation systems that use interactive visual scaffolds to support spoken knowledge externalization, examining how dialogue, its visual representation, and user–system interaction inform their design.

\noindent\textbf{Mixed-Initiative Systems  |  }
\textit{Mixed-initiative systems} are interactive systems in which control over an interaction is shared between users and (intelligent) agents \cite{tobias2025design}, such that either party may take the lead, contribute, or defer as the situation demands \cite{Horvitz99, allen1999mixed}.
The notion of \emph{initiative} originates in the study of dialogue itself, where it describes which participant currently directs the flow of a conversation and how this control passes between speakers \cite{walker1990mixed}.
This makes the concept a natural lens for dialogue augmentation systems: as they shift from passive documentation towards proactive intervention, they increasingly act as an additional facilitator in the dialogue, whose initiative must be coordinated with that of its human participants.
Mixed-initiative offers a principled approach to this coordination, as coupling human agency with automated assistance can preserve users' sense of control while extending what they can accomplish alone \cite{heer2019agency, amershi2019guidelines}.
Yet, existing dialogue augmentation systems largely adopt a fixed allocation of initiative, either acting only upon explicit user requests \cite{Kalnikaitundefined2012markup, molinaleon2025talk, vanderLinden2023MediCoSpace} or intervening according to predefined, system-driven rules \cite{wang2010idea, reicherts2022extending, shin2022chatbots}.
These approaches raise questions about how users and systems can jointly create, refine, and use visual scaffolds as dialogue unfolds. Our framework connects these interaction considerations with the practices and challenges of spoken knowledge externalization.

\section{Methodology}
To inform a conceptual framework~\cite{conceptualFramework} for intelligent dialogue augmentation, we conducted semi-structured interviews with nine practitioners in organizational consulting and healthcare. This approach allowed us to explore situated practices and challenges of SKE, examine the role of visual scaffolds, and elicit practitioners’ perspectives on opportunities for mixed-initiative interaction. We first present our scoping questions, followed by participant recruitment, interview procedure, and analysis. 

\iviaparagraph{Scoping Questions}
We focus on the following questions: 
\begin{itemize}[noitemsep,topsep=0pt]
    \item[\textbf{Q1}] \textbf{Characterization:} How can we characterize \emph{spoken} knowledge externalization processes across domains in terms of their goals, structure, and context?
    \item[\textbf{Q2}] \textbf{Visual Scaffolding:} What is the role of epistemic visual representations for joint note-taking? What are the properties that make them useful facilitators?
    \item[\textbf{Q3}] \textbf{Challenges:} What practical challenges arise during unsupported spoken knowledge externalization? How is such tacit knowledge then stored, transferred, and reused?
    \item[\textbf{Q4}] \textbf{Opportunities:} What features would practitioners envision for an automated dialogue augmentation system? How do they envision collaborating with such a system in the spoken knowledge externalization process?
\end{itemize}

\iviaparagraph{Recruitment}
We interviewed nine domain practitioners: five from organizational consulting (\forwardrefcl{OC1}{ColorOC}\,--\, \forwardrefcl{OC5}{ColorOC}) and four working in patient consultation in health (\forwardrefcl{HC1}{ColorHC}\,--\, \forwardrefcl{HC4}{ColorHC}) as summarized in \Cref{tab:participants}.
Participants were recruited via snowball sampling.
These domains were chosen to capture diverse dialogue contexts and to explore shared and context-specific requirements across contrasting dialogue settings. Organizational consulting typically involves facilitated small-group discussions---closely aligned with Nonaka’s model of organizational knowledge creation \cite{nonaka1994knowledge}---while healthcare interactions often occur in another common elicitation setting: dyadic interviews \cite{vanderLinden2023MediCoSpace}.

\begin{table}[H]
    \centering
    \vspace{-1em}
    \caption{Overview of the domain experts in our interview study.}
    \label{tab:participants}
    \begin{tabular}{lcccc}
        \toprule
        \textbf{PID} & \textbf{Occupation Domain} & \textbf{Gender} & \textbf{Age} & \textbf{Experience} \\
        \midrule
        \defcl{OC1}{ColorOC}  & Org.\ Consultation  & M & 18--29 & $\leq$ 5yrs\\
        \defcl{OC2}{ColorOC}  & Org.\ Consultation  & M & 30--44 & 5--10yrs \\
        \defcl{OC3}{ColorOC}  & Org.\ Consultation  & M & 30--44 & 5--10yrs\\
        \defcl{OC4}{ColorOC}  & Org.\ Consultation  & M & 45--59 & $\geq$ 10yrs\\
        \defcl{OC5}{ColorOC}  & Org.\ Consultation  & M & 45--59 & $\geq$ 10yrs \\
        \defcl{HC1}{ColorHC}  & Med.\ Consultation  & M & 18--29 & $\leq$ 5yrs\\
        \defcl{HC2}{ColorHC}  & Med.\ Consultation  & M & 60--64 & $\geq$ 10yrs\\
        \defcl{HC3}{ColorHC}  & Med.\ Consultation  & M & 30--44 & $\geq$ 10yrs \\
        \defcl{HC4}{ColorHC}  & Med.\ Consultation  & F & 30--44 & $\geq$ 10yrs \\
        \bottomrule
    \end{tabular}
\end{table}

\iviaparagraph{Interview Process}
We followed deMarrais's qualitative interviewing guidelines~\cite{demarrais2004qualitative} and drew methodological inspiration from prior interview studies~\cite{davidson2024qualitative, piorkowski2021multidisciplinary}.
Each session lasted 45–60 minutes and followed a semi-structured format, allowing for consistent coverage and participant-led elaboration \cite{johnson2002elicitation}. 
Participants were introduced to the concept of knowledge externalization through dialogue and answered a set of questions while sketching on a collaborative board to externalize their thinking. They were asked to describe the types of dialogue they typically encounter in their practice and to classify them using Clark’s axes of dialogue \cite{clark1996using} (see \autoref{fig:knowledge-sharing-eval}).
The interview then shifted toward identifying common challenges, with participants reflecting on what frequently goes wrong in such communicative settings.
Following this, we explored their use of visual templates for supporting recollection or structuring conversations.
Where relevant, participants were asked to elaborate on the properties of these templates and the specific roles they play as visual scaffolds. The interview concluded with an open-ended discussion inviting participants to imagine a mixed-initiative workflow, including how they would share initiative with an automated system and what interactions and feedback would support this collaboration in practice.
Finally, we included a brief contextual inquiry component, in which experts walked us through their current workflows, tools, and pain points (\autoref{sec:domain-scenarios})---an approach shown to yield richer insight into situated practices \cite{beyer1997contextual}.
All interviews were recorded and transcribed with participants' consent.

\iviaparagraph{Analysis}
Transcripts were analyzed using an abductive, ``\textit{constructivist grounded theory}'' approach \cite{chametzky2016coding} by three independent coders. The analysis followed three stages: in-situ notation during interviews, independent open coding \cite{creswell2016qualitative} on initial transcripts to establish a preliminary codebook, and iterative refinement across all transcripts. Discrepancies were resolved through regular alignment meetings until full consensus was reached, synthesizing initial codes into challenges (\forwardrefclb{C1}{ColorC}-\forwardrefclb{C8}{ColorC}) and guidelines (\forwardrefclb{G1}{ColorG}-\forwardrefclb{G6}{ColorG}).
To develop the framework, we synthesized these findings with concepts from prior literature, using reported practices and envisioned opportunities to specify the relationships between its components.

\section{Domain Specific Scenarios} 
\label{sec:domain-scenarios}
Drawing on contextual inquiry with practitioners, we describe two scenarios that illustrate SKE and the use of visual scaffolds in consulting and healthcare. These scenarios provide context for the subsequent discussion of challenges and design opportunities.

\iviaparagraph{An ``Internal View'' in Organizational Consulting. }
\label{sec:casestudyConsulting}
Practitioners \refcl{OC2} and \refcl{OC3} walked the authors through a typical group consultation.
Consultation sessions aim to solve another company’s problem by identifying the factors and processes behind it. They often occur multiple times to build a fuller picture. Each session is a moderated small-group discussion with participants from different departments to provide diverse perspectives and capture cross-department processes.
Domain practitioners use a visual epistemic representation of the organization, such as a business model canvas, to support discussions---an \textit{``internal view''}. Our expert consultants deconstruct the organization into \emph{data}, \emph{assets}, \emph{performance}, \emph{organization}, \emph{experience}, and \emph{customer} layers. In consultations, they print the scaffold and jointly annotate it with keywords on post-it notes attached to the relevant \emph{layers}. The goal is to identify organizational challenges and potential.

\iviaparagraph{Doctor--Patient Consultations. }
\label{sec:casestudyHealth}
To ensure informed decision-making, first data is gathered before a doctor makes a decision. Healthcare consultants \refcl{HC3} and \refcl{HC4} assessed this scenario with the authors. 
Doctor--patient consultations typically have three parts (\refcl{HC3}): (1) eliciting patient information (medical and family history), (2) educating the patient by explaining differential diagnoses, and (3) decision-making by the doctor. Key information and conclusions are later recorded in electronic medical records (EMRs). However, these interactions can be challenging (\refcl{HC4}). During the consultation, patients may give fragmented accounts or struggle to recall relevant details, and limited health literacy may further complicate this exchange (\refcl{HC3}, \refcl{HC4}). To distinguish among possible diagnoses, doctors often need to prepare questions in advance and adapt them in light of the patient's responses (\refcl{HC4}).
When explaining these possibilities, doctors can use visual scaffolds to tailor the level of detail to each patient's understanding, simplifying complex medical information or elaborating where needed.

\section{A Conceptual Framework for Dialogue Augmentation}\label{sec:framework}
We propose a conceptual framework for intelligent dialogue augmentation comprising three interconnected concepts (see \Cref{fig:teaser}): \protect\blackcircle{A} Conversational Knowledge Sharing, where participants collaboratively surface insights; \protect\blackcircle{B} Interactive Visual Scaffolding, where these insights are represented, refined, and aligned with an underlying knowledge structure; and \protect\blackcircle{C} Mixed-Initiative Interactions, where users and systems jointly develop understanding through visual scaffolds and intelligent interventions. These components are interdependent: dialogue informs the visual representation, while the evolving representation can prompt further elicitation, clarification, and revision. Mixed-initiative interaction concerns how users and systems jointly capture, refine, and use this representation to support the dialogue. Sections~\ref{sec:dialogue-scenarios}--\ref{sec:challenges} characterize conversational knowledge sharing and visual scaffolding and identify challenges in their interaction. Section~\ref{sec:guidelines} develops the mixed-initiative component through formative guidelines informed by these challenges and practitioners’ envisioned opportunities. \Cref{fig:augmentation-dimensions} illustrates how initiative can be distributed in \protect\blackcircle{C}, from unguided dialogue to proactive system interventions.

\subsection{Characterizing Spoken Knowledge Externalization}\label{sec:dialogue-scenarios}
\begin{figure}[]
    \centering
    \includegraphics[width=\linewidth]{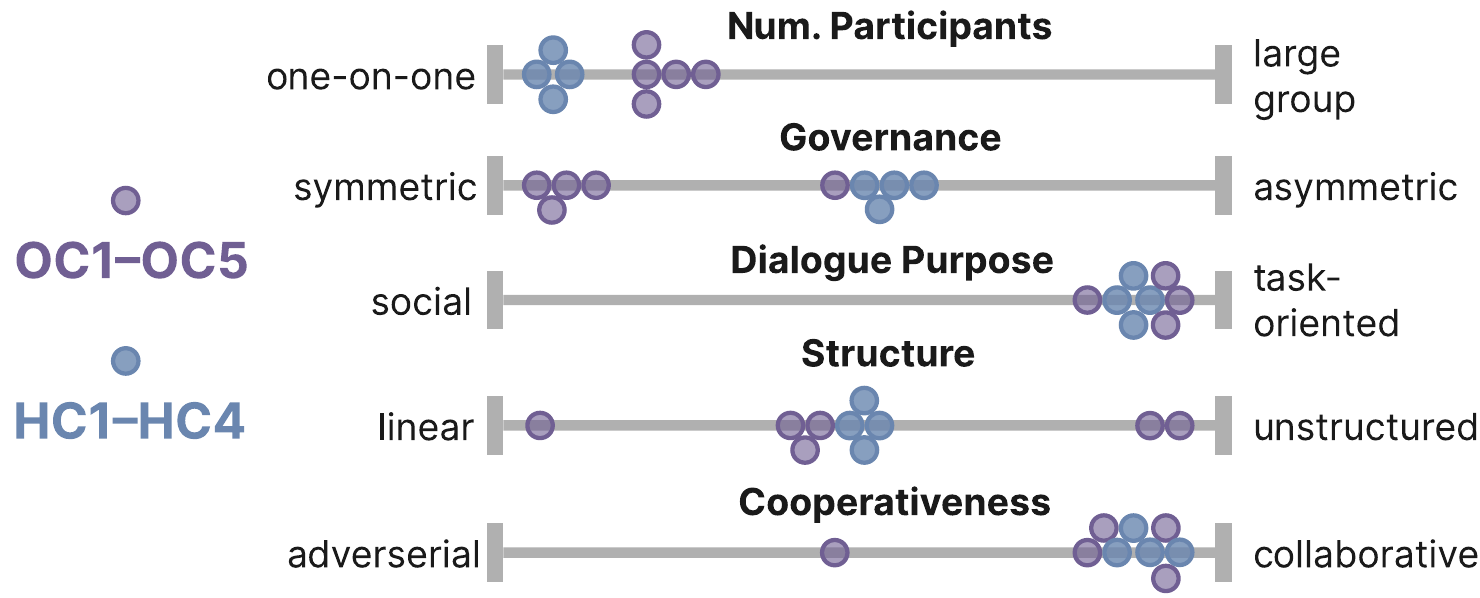}
    \vspace{-1em}
    \caption{Participant-reported dialogue characteristics across organizational consulting and healthcare, mapped along five axes adapted from Clark’s dialogue framework.}
    \label{fig:knowledge-sharing-eval}
\vspace{-1em}
\end{figure}

We characterize conversational knowledge sharing along five analytical axes informed by our interview results and Clark's theory of \emph{Dialogue as a Joint Activity} \cite{clark1996using}: number of participants, governance, dialogue purpose, structure, and cooperativeness. 
Participants’ qualitative assessments (\Cref{fig:knowledge-sharing-eval}) indicate predominantly collaborative and adaptive dialogue across both domains. Healthcare interactions tend to be dyadic and asymmetric in governance, while consulting involves more group-based exchanges. All participants characterized their dialogue purpose as task-oriented; we therefore do not discuss this dimension further.

\noindent\textbf{Number of Participants  |  }
Nonaka’s model of knowledge creation situates externalization within small, diverse group settings where multiple perspectives converge to enable decision-making \cite{nonaka1994knowledge}. However, elicitation may also occur in dyadic or one-on-one contexts---for example, through interviews \cite{hogan2016elicitation}. Our interview data confirms both dimensions. Participants consistently emphasized the value of heterogeneous small groups to enrich dialogue. As \refcl{OC2} stated, \textit{``The goal is that you have a very heterogeneous group in front of you [\ldots] different backgrounds [\ldots] If the group is too large [\ldots] you will lose information.''} On the other hand, \refcl{HC4} emphasized the value of more personal one-on-one elicitation: \textit{``it builds the rapport and the trust. I’m not just treating you as a medical problem. I’m here to address you as a person''}.

\noindent\textbf{Governance  |  }
Tacit knowledge sharing typically occurs between interlocutors with different experiential or disciplinary backgrounds. This asymmetry often necessitates that some participants take on the role of facilitators---either assigned or emerging organically---to mediate and guide the conversation. Clark’s framework describes how dialogue participants jointly build meaning by coordinating common ground. This was reinforced across our interviews: multiple participants described themselves or others as elicitors whose task was to ``ask the right questions.'' For instance, \refcl{OC1} stated, \textit{``The biggest part for us [as elicitors] is to ask questions and to ask the right questions.''} Yet, as \refcl{HC3} noted, formulating such questions may require significant domain preparation: \textit{``It might take [students] 5 or 10 hours to read enough about this to feel like they would even know what questions to ask.''}
Interviewees also varied in their approach to initiating elicitation. Some started with very specific questions to steer the conversation toward known gaps. \refcl{OC3} noted, \textit{``Usually I start with quite specific questions that can lead to the topic.''} Others preferred to begin broadly to avoid introducing bias. \refcl{HC4} shared, \textit{``So I start out very broad because I don’t want to bias people. I want to hear what they think is the important thing to tell me, and then I narrow it down.''}
Furthermore, interlocutor dynamics are often uneven. One consultant, \refcl{OC3}, observed: \textit{``Most of the time [\ldots] you have one or two or maybe three that are quite in the forefront [\ldots] and you, as moderator, have to get the rest.''} This illustrates potential group asymmetry and the burden placed on facilitators to balance contributions across a group.

\noindent\textbf{Structure  |  }
Spoken knowledge externalization unfolds as a non-linear process that oscillates between \emph{diffusive} phases---open-ended, creative exploration---and \emph{convergent} phases focused on alignment and synthesis. This structure reflects the dual goals of surfacing novel insights and consolidating them into actionable understanding. Interview participants described these dynamics in practice. For instance, \refcl{OC1} remarked, \textit{``Sometimes these discussions are beneficial for other ideas [\ldots] but at some point, you have to bring them back to the real discussion.''} Another consultant discussed how conversations frequently loop back, especially when using visual aids: \textit{``We often have to get back and add some new elements.''} This iterative quality also reflects the challenge of maintaining shared understanding, especially in domains like healthcare where complexity and ambiguity are high. As \refcl{HC4} noted, \textit{``There are literally thousands of conditions that could walk in your door [\ldots] I might have 10 or 12 questions about that condition.''} These examples illustrate the fluidity and reactivity of spoken externalization, highlighting the importance of tools or facilitation methods that support re-orientation and refinement.

\noindent\textbf{Cooperativeness  |  }
Finally, externalization has a fundamentally cooperative orientation. Interlocutors generally aim to render their tacit insights available to others in service of a shared goal, such as making a better-informed decision. Across interviews, this collaborative intent was consistently foregrounded. As participant \refcl{OC3} described, discussions are shaped by mutual curiosity and an effort to ``understand what others are trying to say''. However, collaboration is not always free of friction. One organizational expert noted that individuals may strategically withhold information to retain influence or avoid risk, a phenomenon also documented in prior literature on organizational behavior \cite{li2007web}. Thus, while cooperation is a defining feature, it may be uneven, requiring moderators or systems to foster trust and create safe conditions for full disclosure.

\subsection{The Role of Visual Scaffold in SKE}\label{sec:visual-scaffold}
Our interviews illustrate how visual scaffolds support inquiry, the expression of emerging knowledge, and communication. We organize these accounts around three complementary roles. These roles can overlap as dialogue moves between open-ended exploration and convergence toward shared understanding.

\noindent\textbf{Investigative and Elicitation Tools | }
Visual scaffolds help participants jointly surface unknowns and articulate knowledge that is difficult to express. \refcl{OC1} emphasized their investigative use:
\textit{``It’s not beneficial for the customer if we draw a final solution for the issue. It’s more about asking them, what’s the real issue?''}
Such representations support collaborative sense-making rather than prescriptive problem-solving, serving as tools for inquiry rather than answers in themselves. They also support elicitation when conversations concern complex, abstract, or difficult topics. \refcl{OC2} explained:
\textit{``You start to break down that complexity with the internal view model, and people are able to talk about it then.''}
Similarly, \refcl{OC3} noted:
\textit{``It helps you speak also about more complex or more difficult topics.''}
These accounts illustrate how scaffolds can mediate externalization by making difficult concepts available for discussion.

\noindent\textbf{Representational and Expressive Tools | }
Visual scaffolds support the externalization of tacit knowledge into structured, shareable forms. These intermediary representations must remain faithful to the knowledge expressed while being accessible and glanceable during interaction. Their content develops incrementally alongside dialogue, as \refcl{OC1} described:
\textit{``Afterwards, you go layer by layer [\ldots] and you can also afterwards put in the relationships, put in the elements, the attributes.''}
Thus, the representation evolves through the conversation rather than remaining fixed. Beyond structuring information, scaffolds support free-form note-taking, layered annotations, and ambiguous content that resists formalization. This combination of structure and openness accommodates both logical clarity and human nuance: an open, flexible canvas supports exploration, while more structured visuals support consolidation and knowledge transfer.

\newpage\noindent\textbf{Communicative Tools | }
Visual scaffolds ground dialogue in a shared visual context, helping participants communicate across different mental models, levels of domain knowledge, and communication styles. \refcl{OC3} highlighted their potential to address information asymmetries:
\textit{``You have really an information asymmetry between participants---voluntarily or not [\ldots] [visualization makes the decision process] much more accessible.''}
Several participants also emphasized joint note-taking and live annotation as ways to support inclusion and transparency by enabling interlocutors to contribute to the shared representation. As \refcl{OC3} noted:
\textit{``A lot of people can better deal with visual information than only text or speech.''}
These accounts suggest that visual scaffolds can make both contributions and decision processes more accessible, supporting shared understanding alongside inquiry and expression.

\subsection{Challenges}\label{sec:challenges}
The reported practices reveal eight challenges in surfacing, representing, and sharing knowledge through dialogue. We group these by their primary focus: \blackcircle{A} conversational knowledge sharing (\forwardrefclb{C1}{ColorC}-\forwardrefclb{C3}{ColorC}) and the \blackcircle{B} representation and sharing of externalized knowledge (\forwardrefclb{C4}{ColorC}-\forwardrefclb{C8}{ColorC}). These groups overlap: creating a representation can disrupt dialogue, while its structure can influence what participants express and understand. Together, the challenges identify needs that mixed-initiative augmentation could address.

\dimension{\defclb{C1}{ColorC} Lack of (Shared) Vocabulary}{Challenge_color}{When interlocutors come from divergent disciplinary backgrounds or hold differing mental models about the topic under discussion, this challenge arises naturally and often remains implicit and unresolved.}{}
{Nearly all interviewees pointed to this as a fundamental barrier to effective knowledge sharing, as a considerable amount of time is spent on aligning on terminology.
Before any productive exchange can occur, this \textit{``warm-up period''} (\refcl{OC4}) is required to gradually clarify what they mean by key terms. But when listeners assume that unfamiliar terms will be clarified later or hope that contextual cues will eventually make the meaning clear, misalignment can persist unnoticed. As \refcl{OC3} noted for an organizational setting, \textit{``they had for one term within a company 5 different definitions, but they don’t know it.''}. \refcl{HC3} observed similar misalignments in the healthcare domain between patients or caregivers and medical professionals: \textit{``[Patients] might say, ‘Oh, my parent has [\ldots]’ and they might not know the word for diabetes and use a colloquial term.''} This disconnect necessitates a sensitive, adaptive approach to dialogue from the experts: \textit{``Address their questions at the level of literacy that their patient or their client is at''}. In addition, speakers may unintentionally overcomplicate or oversimplify their explanations, while listeners may not have the literacy to articulate what they mean or how to interpret what is being said.
}

\dimension{\defclb{C2}{ColorC} Generating Knowledge Representations}{Challenge_color}{Spoken dialogue is inherently transient and unstructured, making it difficult to translate into a form that endures beyond the moment and captures the evolving nature of knowledge.}{}
{While the transformation from tacit to explicit knowledge often begins through speech, it is rarely sufficient to rely solely on spoken utterances --- particularly when the knowledge must be preserved, revisited, or shared in future contexts. Li et al. \cite{li2007web} describe a broader \textit{``lack of platform and environment''} for knowledge capture. Without representational frameworks, insights tend to remain ephemeral, fragmentary, and highly dependent on individual memories or interpretations.
Participants emphasized the importance of durable artifacts, yet also highlighted the difficulty of creating them. The knowledge representations need to be glanceable enough to support ongoing discussion, but also sufficiently rich to enable deeper interpretation and reuse. Additionally, interviewees (\refcl{OC2}, \refcl{HC1}) pointed to difficulties around versioning and the evolving nature of knowledge. ``We often revise the notes afterward because something new came up.'' 
Representing spoken knowledge is riddled with tensions between clarity and complexity, subjectivity and standardization, immediacy and long-term utility. 
}

\dimension{\defclb{C3}{ColorC} Retaining Conversational Effectiveness}{Challenge_color}{
While externalizing tacit knowledge, dialogue must be supported by strategies and roles that preserve its \textit{conversational effectiveness}, as otherwise it is disrupted by conversational drift, cognitive overload, or procedural interruptions, such as note-taking.
}{}
{%
Our experts reinforced this challenge by pointing out the different types of disruption. A common concern was the potential for \textit{distractions and loss of focus}. \refcl{HC3} explained, \textit{``They don’t know what to share. So we have to tell them.''} This highlights the importance of the presence of a facilitator who maintains direction and prompts relevant contributions at key moments. \refcl{OC3} summarizes the task as feeling a \textit{``discussion is not fruitful at the moment. So [\ldots] get back to the real issue.''}
Given \textit{temporal continuity}, during conversation ideas unfold non-linearly; participants return to earlier points after new information emerges. In long or more diffuse discussions, this can lead to important ideas being dropped or misunderstood. Our experts therefore describe \textit{note-taking} as both essential and potentially disruptive to the rhythm of dialogue and distracting participants from the ongoing exchange.
For a lot of information, \textit{``it can be overwhelming [and] you might miss something''} (\refcl{OC3}). To overcome this, \refcl{OC1} suggested, \textit{``splitting up the responsibilities. [I.e.,] one is taking notes, the other one is leading the conversation.''} In healthcare, they formalize through roles such as the \textit{medical scribe}, whose sole responsibility is to document the interaction (\refcl{HC1}). Without this support, practitioners struggle to maintain conversational effectiveness, lose valuable insights, derail the externalization process, or overwhelm participants with unstructured input.
}

\dimension{\defclb{C4}{ColorC} Finding Successful Visual Abstractions}{Challenge_color}{
In collaborative context such as dialogue, it requires clarity in visual communication. Visual knowledge representations need to be informative, accessible, and intuitive. 
}
{}
{Otherwise, users face difficulty in understanding or interpreting visual scaffolds.
\refcl{OC1} and \refcl{OC4} report that participants failed to understand visual components and expressed uncertainty about how to appropriately relate information within the visual scaffold.
Consultant \refcl{OC1} noted the need to \textit{``give them an understanding how the visualization works,''} while \refcl{OC4} emphasized that \textit{``the visual tool needs to be accessible''}, underscoring the importance of clarity in visual communication.
}

\dimension{\defclb{C5}{ColorC} Unifying Visualizations with Data Structures}{Challenge_color}{
Visualizations used during dialogue and the underlying data structure they represent often differ due to first informally recoding observations and only later transforming them into a structured data model.
}{}
{%
The experts noted that practitioners often begin by informally recording observations or ideas during an interaction,e.g., by taking notes, only to later transcribe and transfer this information into a structured data model entry. This common workflow disconnects the visualization used during dialogue and its underlying data structure for representation. While adding cognitive and procedural overhead, errors due to memory gaps or misinterpretations may occur when entering the final data entry. \refcl{OC1} pointed to the typical issue of having \textit{``to get back and add some new elements''} to their internal view. This worsens as \refcl{OC3} explained when having \textit{``not only one workshop but mutliples''} as the context develops across multiple sessions. The visualizations thus evolve over time, with missing or misunderstood information gradually being filled in. In health consultations, they combine a method of pairing structured templates with checklist-like annotations, using the \textit{``pedigree page, and in the corner I list the 10 questions that I needed to make sure I asked [\ldots] I turned that into my chart''} (\refcl{HC3}). Similarly, \refcl{OC1} uses \textit{``a certain base template of their notes, and then they would go in later and populate it with more specific information.''} 
Furthermore, practitioners engaged in activities such as grouping, linking, highlighting, and annotating. E.g., relying on spatialization scaffolds, such as sketching an organ or using spatial layouts, helped to convey relationships and support understanding by anchoring data in a meaningful location (\refcl{HC2}). However, these actions must be representable within the data structure.
}

\dimension{\defclb{C6}{ColorC} Capturing Multiple Abstraction Levels}{Challenge_color}{Based on user behavior and the evolving nature of dialogue, note-taking happens on multiple levels of detail that are all relevant to capture for knowledge externalization.
}{}
{%
During interaction, practitioners often rely on brief, high-level notes in order to avoid interrupting the conversational flow and to ensure the notes remain quickly glanceable or \textit{semantically salient} \cite{kulvicki2010knowing}. These initial annotations often serve as scaffolds for more detailed elaboration after the fact -- adding depth, contextual nuance, and clarity. Based on Bolinska's notion \cite{bolinska2016successful}, successful epistemic representations must contain \textit{sufficiently accurate information} for user's particular purpose, which may include later stages of reflection, collaboration, or information sharing.
Interlocutors may have differing backgrounds or familiarity with a topic, necessitating layered representations that allow for both overviews and deep dives \refcl{OC3} observed the presence of \textit{``very sketch conceptual [\ldots] and very detailed and solution-oriented contexts''} in professional settings, such as workshops or medical interactions for externalizing knowledge. E.g., patient letters often require translation from dense, technical language into more accessible summaries as \textit{``physicians will just skim over a lot of stuff, because, like, Oh, this is too much information.''} (\refcl{HC1}). Similarly, to balance abstraction levels \refcl{OC3} noted: \textit{``If there are a lot of abbreviations, [\ldots] a legend on the side''} can help. This raises the challenge for visual scaffolds to support structured and unstructured layers of annotation. \refcl{OC1} described how users \textit{``add boxes as elements which will be the post-its,''} but also emphasized that \textit{``it’s necessary to explain why an element is there, or what it is.''} These add a form of supplementary comments or free-text attributes, especially when keywords alone are insufficient: \textit{``No, they (keyword annotation) are not always clear, at times, we have to add additional (free text) attributes.''} (\refcl{OC2}). Lacking a method to capture such context can pose a risk to long-term knowledge preservation. As \refcl{OC1} warned, \textit{``If they (don’t recollect correctly) about this note, what this means and otherwise, this information would be lost.''}
}

\dimension{\defclb{C7}{ColorC} Mitigating Note-Taking Bias}{Challenge_color}
{%
    Note-taking is of subjective nature and often reflects the individual biases of the those capturing the information. Bias must be mitigated to increase completeness, accuracy and comprehensiveness of the documentation and avoiding overreliance on (partial) notes.  
}
{}
{%
\refcl{OC5} noted \textit{``he who writes, persists''}, highlighting how the person in control of the notes can shape the interpretation and emphasis of what is recorded. This aligns with recent work, suggesting collaborative note-taking to reduce individual cognitive load and increase completeness and accuracy of the resulting documentation \cite{costley2021collaborative}. Multiple perspectives often contribute to a more balanced and comprehensive result~\cite{jentner2018minions}.
However, in practice, as denoted by our experts, note-taking is frequently uneven, as differences in individual capability or attentiveness can lead to information loss or distortion. E.g., in healthcare, \refcl{HC1} observed that \textit{``some physicians were just really bad at documenting,''} and \textit{``some physician notes are like super bare-bones and it's not clear.''} This reflects literacy or familiarity bias in documentation practices, where some contributors may consistently under-document important details.
In workshop settings, the act of recording information on a shared visual scaffold can unintentionally fix ideas in place. As \refcl{OC5} noted, \textit{``when we note something on the board, and it is fixed--you don't really get away from it anymore.''} I.e., once information is captured in a visual or written form, it can take on a sense of authority or finality, even if it does not (fully) reflect the collective understanding.
}

\dimension{\defclb{C8}{ColorC}%
Sharing and Maintaining Interpretability%
}{Challenge_color}
{%
Once documented, knowledge must be shared in real time and over the long term. Real-time information sharing allows mutual understanding, prompting clarification and in-the-moment agreements. While, sufficient contextual information or semantic clarity needed for information to be shared long-term to avoid fragile representations when revisiting. 
}{}
{%
Shared visual scaffolds can transform note-taking into a collaborative and shared activity. Interlocutors can verify and align on the evolving knowledge structure, enhancing mutual understanding. Dialogue participants may jointly agree on shorthand, symbols, or keywords during a session but these elements might lose their meaning when revisited later or by individuals not present at creation.
\textit{``If you see an internal view from 2 weeks ago and you're like, I have no idea what this means, the only solution then is to go to the customer again''} (\refcl{OC3}), highlighting the fragility of shared representations when lacking (semantic) context. Finally, while documenting entries should summarize the knowledge and convey meaning over time or to others, compression or ambiguity can result negatively.
}

\section{Guidelines for Mixed-Initiative Dialogue Augmentation}
\label{sec:guidelines}
Building on the characterization of conversational knowledge sharing and visual scaffolding (Q1–Q2), the identified challenges (Q3), and practitioners’ envisioned opportunities (Q4), we propose six design guidelines for mixed-initiative dialogue augmentation. These guidelines address how users and systems could jointly capture, refine, and use visual representations to support spoken knowledge externalization.
For each, we connect practitioner insights with relevant literature and explain which challenges it is intended to address \Cref{tab:challengesVSguidelines}.

\begin{figure*}[t]
\vspace{-1em}
    \centering
    \includegraphics[width=.9\linewidth]{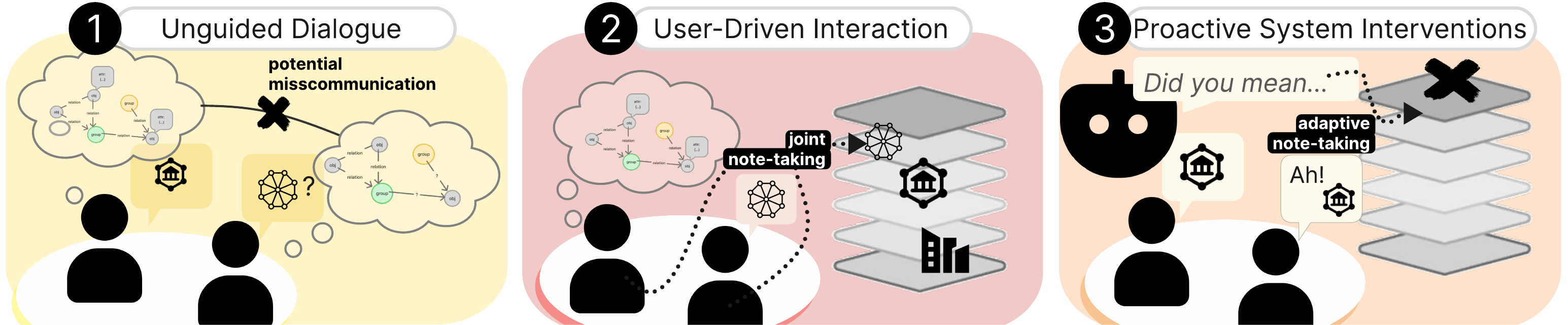}
    \caption{Conceptual illustration of three interaction modes in visual dialogue augmentation systems: (1) Unguided dialogue lacks visual scaffolding, increasing miscommunication and misalignment. (2) User-driven interaction uses shared visual scaffolds for joint note-taking and mapping to data structures, improving understanding. (3) Proactive interventions add system-led augmentations (e.g., clarifications) to provide adaptive support and reduce misalignment.}
    \label{fig:augmentation-dimensions}
\vspace{-1.5em}
\end{figure*}

\begin{table}[H]
\caption{A summary of how our proposed guidelines (\forwardrefclb{G1}{ColorG} -- \forwardrefclb{G6}{ColorG}) intended to address identified challenges \refclb{C1} -- \refclb{C8}.}
    \centering
    \begin{tabularx}{\linewidth}{@{} >{\raggedright\arraybackslash}p{4cm} *{6}{>{\centering\arraybackslash}p{0.2cm}} @{}}
    \toprule
    & \forwardrefclb{G1}{ColorG} & \forwardrefclb{G2}{ColorG}& \forwardrefclb{G3}{ColorG} & \forwardrefclb{G4}{ColorG} & \forwardrefclb{G5}{ColorG} & \forwardrefclb{G6}{ColorG} \\
    \midrule
    \textbf{\refclb{C1} Shared Vocabulary}      & & & \checkmark & \checkmark &  &  \\
    \textbf{\refclb{C2} Knowledge Represent.}    & \checkmark & & \checkmark & &  \checkmark & \\
    \textbf{\refclb{C3} Conversational Effectiv.} & \checkmark & \checkmark & & & & \checkmark \\ \hline
    \textbf{\refclb{C4} Visual Abstractions} & & \checkmark & & & & \\
    \textbf{\refclb{C5} Visual and Data Struct.}             & \checkmark & & & \checkmark & & \checkmark \\
    \textbf{\refclb{C6} Note-Taking Abstraction}             & \checkmark & & & \checkmark & & \\
    \textbf{\refclb{C7} Note-Taking Bias}             & \checkmark & & & & & \\
    \textbf{\refclb{C8} Sharing and Interpre.}             & & & & & & \checkmark \\
    \bottomrule
    \end{tabularx}
\label{tab:challengesVSguidelines}
\end{table}

\iviaparagraph{\defclb{G1}{ColorG} \textbf{Schema-Aware Automated Documentation}}
Challenges \refclb{C2}, \refclb{C3}, \refclb{C6}, and \refclb{C7} relate to the difficulty of extracting knowledge representations through manual note-taking, which can interrupt the flow of conversation and introduce individual bias.
A fundamental task for such a system is therefore the automatic documentation of dialogue through speech transcription and keyword extraction. Prior studies of automated clinical documentation report benefits for cognitive load, engagement, and note completeness~\cite{coiera2018digital, li2021digital}. As echoed by \refcl{OC4}: \textit{“If I’d have a documentation tool, I could focus more on the discussion [\ldots] the expert may be even less shaped by the notes.”}
 To connect the scaffold with its underlying knowledge structure (\refclb{C5}), captured entities should be mapped to relevant visual elements and structured data models \cite{li2021digital}. This requires encoding scaffold and database schemas into speech processing systems~\cite{imrattanatrai-fukuda-2023-end, jin-ji-2024-schema}.

\iviaparagraph{\defclb{G2}{ColorG} \textbf{Choosing Visual Representations that Provoke Desired Elicitation}}
Visual scaffolds should balance accurate, faithful information with semantic salience, that is, being easily interpretable and meaningful to users (\refclb{C4}). They should remain glanceable, so users can quickly grasp their structure without a steep learning curve, yet concrete and structured enough to clearly signal what is being asked of interlocutors (\refclb{C3}).
This trade-off becomes easier to navigate when the desired elicitation outcome is clearly defined. For example, eliciting or communicating highly specific information from a relatively homogeneous group of experts may call for a detailed, structured representation~\cite{lin2023datahunches}. In contrast, supporting the exploratory evaluation of an issue among a heterogeneous group may call for a more abstract, flexible representation that accommodates diverse perspectives and an open-ended inquiry.

\iviaparagraph{\defclb{G3}{ColorG} \textbf{Highlighting Emerging Patterns for Decision-Support}}
As participants add, relate, and refine annotations, mixed-initiative systems could highlight redundancies or emerging patterns to support shared understanding and the development of coherent representations (\refclb{C1}, \refclb{C2}). 
Automated visual systems may further support self-organization and decision-support by recognizing redundancy and emerging patterns. \refcl{OC2} proposed that \textit{“if there’s too many elements on it [\ldots] the system could suggest things that could be combined or consolidated.”} \refcl{OC3} also highlighted the value of structured support through visual tools: \textit{“It could serve, for example, as structure through the internal view. [\ldots] With some kind of wizard, really.”} They also speculated that \textit{maybe in the far future we might be able to recognize these patterns and also give the right consultancy.”} These accounts motivate pattern-based assistance for organizing contributions and informing decisions. In a mixed-initiative workflow, detected patterns should remain proposals for participants to interpret and refine, with user control supported through \forwardrefclb{G5}{ColorG} and intervention coordinated through \forwardrefclb{G6}{ColorG}.

\iviaparagraph{\defclb{G4}{ColorG}\textbf{ Provide Coordinated Views Across Levels of Detail}}
Scaffolds should support different levels of expertise and information need while preserving a coherent shared representation (\refclb{C1},\refclb{C6}). 
 \refcl{HC4}  gave an example from healthcare where medical professionals adapt communication formats to the recipient: \textit{“If you’re looking at medical records, the first place you go is a letter from a doctor to a doctor because it’s got all the information distilled to its basic truth, [\ldots] You write a letter to your patient, and it’s really different.”} This motivates coordinated views tailored to different audiences and contexts \cite{bao2025words}.
Such views should support both glanceable summaries during dialogue and details on demand~\cite{Shneiderman} (\refclb{C5}), potentially including access to the spoken transcript. As \refcl{OC1} explained: \textit{“We have steps from one to ten: I think that’s the first part where it’s generic [\ldots] The last step is called detailed visualization where you have elements with attributes, with detailed explanations, with relationships to each other.”}
Keeping these levels synchronized could let users shift perspectives without losing coherence.

\iviaparagraph{\defclb{G5}{ColorG} \textbf{Incorporating User Feedback}}
Incorporating user feedback is essential for both the accuracy of the knowledge representation (\refclb{C2}) and user trust. Collaborative note-taking has been shown to improve completeness and reduce cognitive load \cite{costley2021collaborative}, but these benefits depend on users retaining control over the content, so they can correct misassignments, add missing relations, or refine the structure.
Given the tacit and ambiguous nature of the knowledge being externalized, users should also be able to enrich the visual representation beyond what automated systems capture, such as adding free-text attributes, linking elements, applying color coding, and annotating with contextual explanations.  \refcl{OC3} described existing practices: \textit{“We add elements, either with post-its or with small boxes on Miro,”} highlighting the value of visibility and traceability: \textit{“Each participant can see afterward what they’ve done so far.”} \refcl{OC2} likewise noted: \textit{“If you want to start to use color coding for certain things, that’s possible.”}
Direct contribution should remain possible alongside automation.
\refcl{OC1} emphasized: \textit{“You can also involve the participants here and let them collect their own ideas on their own sticky notes.”} Similarly, \refcl{OC4} envisioned spoken steering: \textit{“you should be able to utter spoken commands; remember this.”} Systems should also expose uncertain interpretations, provide explanations traceable to prior contributions, and request clarification when appropriate. These mechanisms could support semantic fidelity and user confidence by making knowledge construction inspectable and revisable, rather than dependent on opaque automated decisions.

\iviaparagraph{\defclb{G6}{ColorG} \textbf{Designing System Feedback and Guidance}}
Beyond passive documentation, participants also expressed a desire for analytic and suggestive features that actively engage with the content (cf. \cref{fig:augmentation-dimensions}). For instance, \refcl{OC2} envisioned a system that proposes structural adjustments based on the underlying data structure (\refclb{C5}): \textit{“I would propose it because of this and that, it would make sense to relate this to customer data. How about moving it?”}. Guidance could also draw attention to overlooked topics: \textit{“Have you thought about processes and organization as well? Just to nudge people in that direction,”} or  \textit{“If there’s nothing on a layer, that could be a suggestion [\ldots] encouraging to think one more time about [the missing aspect].”} 
Tracking unresolved points and providing timely reminders or summaries could improve conversational continuity and completeness within \refclb{C3}.
Drawing on dialectic in organizational learning \cite{nonaka1994knowledge}, such support could help examine differing viewpoints and refine understanding (\refclb{C8}). A proactive LLM agent might act as a moderator or thinking partner~\cite{chiang2024devils}, using the context of the evolving scaffold \cite{Staehle_2026_VACP} to spot gaps and prompt further exploration, while respecting participants’ agency and calibrating interventions carefully. \refcl{OC2} favored light guidance, while 
\refcl{OC3} was reluctant about intervention but found it acceptable if minimally invasive: \textit{“It could be also some audio interruption [\ldots] So minimally a invasive `we need to continue'”}.

Participants also envisioned context-sensitive guidance. \refcl{HC3} saw value in guiding questions derived from patient health records, while \refcl{HC1} highlighted the potential to flag critical but underexplored points in real time: \textit{“Don’t come back to a point that the patient said, that is marked as high importance or something.”} They also imagined prosodic cues as useful triggers: \textit{“It detects some like hesitancy in the way the physician talks about something.”}
Despite this potential, automated interventions must be designed with caution. Interventions that are ill-timed or not perceived as useful can quickly erode user trust \cite{boyd2016saywat, chan2025design, li2021digital,zubatiy2021empowering}, particularly in spoken interactions, where the pace of conversation leave little room for error. Getting this balance right requires attention not only to the content of feedback but also to its timing and delivery. One solution is to restructure the dialogue into an iterative cycle of externalization followed by guided interaction, creating space for reflection and targeted system engagement.
Many practitioners envision such systems as passive observers that surface suggestions or track progress in the background, while a designated facilitator or assistant handles intervention. This model could allow the system to maintain relevance and presence without disrupting the conversational flow.

\section{Opportunities for Future Applications}
Based on the derived guidelines, we identified multiple opportunities for features in future applications in spoken knowledge externalization that build upon mixed-initiative principles.   
\\\textbf{Enhanced Information Retrieval:} Schema-aware documentation \refclb{G1}, adaptive visual scaffolds \refclb{G2}, and intelligent system feedback \refclb{G6} can enable more nuanced information retrieval in future systems, supporting queries about past conversations via not just keywords but conceptual patterns in visual form. 
\\\textbf{Personalized Insights:} By highlighting recurring themes or inconsistencies across dialogues \refclb{G3}, systems can generate richer personal insight, further highlighted by the adaptive interfaces \refclb{G2} and tailored towards user preferences based on adaptive feedback. 
\\\textbf{Visual Summarization:} Future systems could provide dynamic visual summarization views that present emerging patterns \refclb{G3} and are tailored to different stakeholders \refclb{G4} present in domains such as consulting or healthcare. 
\\\textbf{Context-Aware Translation:} During complex or technical discourse, future systems building on solid knowledge schemas \refclb{G1} and mechanisms to identify the correct and common visual representations \refclb{G2} of used terminology can mediate through accessible visual representations, which may enhance inclusivity in collaborative settings, e.g., supporting non-domain experts or mediating between domain experts and non-experts.
\\\textbf{Interactive Steering and Adaptive Feedback:} Recent advancements in AI agents allow future systems to go beyond passive support, becoming active yet respectful partners in co-constructing understanding that react to interactive steering and incorporate human feedback \refclb{G5} for future interactions while maintaining the defined documentation schema \refclb{G1}. 
\\\textbf{Intelligent Moderation:} Further, these AI capabilities can be used to make future systems able to prompt users to explore overlooked perspectives and function as a mirror for reflective thinking or guide conversations \refclb{G6}. While these features are complementary, future systems might require only a subset to support their users' needs.

\section{Discussion}
We discuss how the framework can inform system design, the mediating role of visual scaffolds, and practitioners’ concerns, before outlining limitations and directions for future research.

\noindent\textbf{The Framework as a Design Resource  |  }
The conceptual framework brings conversational knowledge sharing, visual scaffolding, and mixed-initiative interaction into a common resource of spoken knowledge externalization. Its contribution lies in making their relationships explicit: dialogue informs an evolving representation, the representation supports further elicitation and interpretation, and users and systems can jointly shape this exchange. This perspective helps connect decisions that might otherwise be considered separately, such as what information to capture, how to represent it, and when to offer assistance. The identified challenges ground these decisions in practitioners’ experiences, while the formative guidelines suggest ways to address them.
The two studied domains illustrate how these relationships can inform different design priorities. In organizational consulting, the existing ``internal view'' scaffold provides a shared structure for contributions from different departments. Automated documentation \refclb{G1} and pattern highlighting \refclb{G3} could support its development, while user feedback \refclb{G5} would allow participants to correct or enrich proposed interpretations before these inform further guidance \refclb{G6}. In healthcare consultations, practitioners described both eliciting patient information and explaining medical information. Here, documentation support \refclb{G1} needs to be considered alongside representations suited to the communicative goal \refclb{G2}, coordinated views for different information needs \refclb{G4}, and guidance sensitive to the consultation context \refclb{G6}. These scenarios illustrate how the framework can connect dialogue practices to representational and interaction choices without prescribing a single workflow. They suggest its potential usefulness as a design resource, rather than demonstrating the effectiveness of the proposed guidelines.

\noindent\textbf{Interactive Visual Scaffolds as Liaisons  |  }
Visual scaffolds do not merely make spoken knowledge visible; their representational structures also shape how knowledge is articulated, organized, and interpreted. 

Across these scenarios, visual scaffolds provide a point of connection between what participants express, how emerging knowledge is structured, and how a system might assist. Their role extends beyond recording dialogue: making an interpretation visible allows participants to examine it, question it, and use it to guide further discussion. This suggests a potential liaison role for systems built around such scaffolds. Analogous to aspects of the human \emph{Liaison} described by Simon et al. \cite{simon2015liaison}, these systems could help bridge domain expertise and formal representations by making their correspondence available for inspection and revision.
This mediating role also means that visual scaffolds can influence the direction of inquiry. Categories can draw attention to overlooked topics while making contributions that do not fit them harder to express; highlighted patterns can prompt reflection while privileging particular interpretations. Mixed-initiative support requires allowing participants to revise the representation and question or defer system suggestions. The scaffold becomes a shared resource for negotiating interpretations, while participants retain authority over meaning and relevance.

\vspace{.5em}
\noindent\textbf{Practitioners’ Concerns  |  }
While the potential of epistemic scaffolds and intelligent, assistive systems is considerable, practitioners voiced a number of concerns that underscore the need for careful system design. First, automated interventions may \textit{undermine professional authority}, motivating discretion in how prompts are delivered. As \refcl{HC1} explained, \textit{``You intervening would even be considered as breaking the wall [\ldots] it could be like undermining, like, hey, you missed this or something [\ldots] So maybe it should actually be private to the doctor, so that they wouldn’t feel as exposed.''}
Second, overly rigid structuring may constrain \textit{human intuition and creative thinking}. \refcl{OC1} cautioned, \textit{``Sometimes there will be new ideas and beneficial ideas for these issues, and they will be lost. We should not miss these wide discussions and trust the human instinct.''}
Third, assistance requires \textit{emotional sensitivity}. As \refcl{HC4} shared, \textit{``You ask what you think is a routine question [\ldots] and the person had 5 miscarriages, and that’s devastatingly sad to them.''} Although they believed systems could be trained to ask questions empathetically, they highlighted the difficulty of recognizing emotional cues and anticipating distress.
Finally, \textit{intentional withholding of knowledge} complicates the assumption that participants share common goals. \refcl{OC3} noted, \textit{``Sometimes people also have an interest in not solving issues.''} Similarly, \refcl{OC5} explained, \textit{``People may want to protect their know-how [\ldots] If I reveal everything, my job will be endangered.''}
These concerns highlight dependencies between the framework’s components: how knowledge is represented and how a system intervenes can influence what participants are willing or able to express. Therefore, decisions about visual scaffolds and system initiative must account for their effects on participants’ agency, trust, and willingness to share knowledge.

\noindent\textbf{Limitations and Future Research  |  }
Our work provides a conceptual framework for intelligent dialogue augmentation, drawing on literature and interviews with nine participants in two domains. Although participants held varied roles and offered diverse perspectives, this small sample may not capture the full range of workflows and needs in other contexts. Similarly, while SKE occurs in many scenarios (\cref{sec:dialogue-scenarios}),  we focus on two core ones: one-on-one interviews and small-group elicitation. As such, our findings should be considered preliminary and formative. Future studies can examine additional scenarios and domains to extend the framework, refine the guidelines, and assess their generalizability. Finally, the practical value of the framework and guidelines remains to be evaluated. Future work could build on these contributions by investigating how the framework informs concrete design requirements and by developing and assessing intelligent dialogue augmentation systems that implement the proposed guidelines.

\section{Conclusion}
In this paper, we presented a conceptual framework for intelligent dialogue augmentation connecting conversational knowledge sharing, visual scaffolding, and mixed-initiative interaction. Drawing on prior literature and interviews, we characterized spoken knowledge externalization and the role of visual scaffolds, identified eight challenges, and proposed six formative design guidelines. The framework highlights how dialogue and visual representations inform one another, and how users and systems could jointly support the elicitation, refinement, and sharing of knowledge. Together, these contributions provide a foundation for designing intelligent dialogue augmentation systems with interactive visual scaffolds.

\newpage
\makeatletter
\def\url@#1{}
\makeatother

\bibliographystyle{adjusted-eg-alpha-doi}  
\bibliography{bibs/template,bibs/anthology}

\clearpage
\newpage

\end{document}